# Closely Spaced Pole-Induced Oscillations in Renewable Energy-Integrated Power Systems

Peng Zhang[1]*

[1]State Key Laboratory of Alternate Electrical Power System with Renewable Energy Sources (North China Electric Power University); Beijing 102206, China

*Corresponding author. Email: hdbjmoonbird@ncepu.edu.cn

**Abstract:** Oscillations pose a persistent and critical challenge to power systems. Over the past three decades, the large-scale integration of renewables has given rise to sustained oscillations excited by small perturbations, posing a serious threat to power system security. Existing theories still lack a clear mechanistic account of this behavior. Here we show that, under persistent random disturbances, oscillation risk is dominated by the location of the pole associated with the oscillatory mode of interest relative to all other poles and zeros in the complex plane, rather than by its absolute location alone. We elucidate the underlying mechanism and characterize the key features of closely spaced pole-induced oscillations. Our findings overcome fundamental limitations of the stability-centered paradigm that has dominated the field for a century and provide a theoretical foundation for assessing oscillation risk in power systems amid the energy transition.

## Introduction

Since the emergence of power system oscillation problems in the 1930s, oscillations have remained a critical concern for power systems (*1-13*). Especially over the past three decades, with the large-scale integration of renewable energy into the grid, oscillation problems have posed a serious threat to the secure operation of power systems (*14-20*). A typical oscillatory phenomenon observed in renewable energy integrated power systems is that the oscillatory mode satisfies the stability criterion, yet the oscillation can persist for minutes to hours, remaining below the onset of nonlinear behaviors such as controller amplitude limiting and component saturation (*20-25*).

Here we reveal that, for an oscillation mode characterized by a pair of complex conjugate poles, the disturbance-induced oscillation risk is dominated by the locations of these poles relative to all other poles and zeros in the complex plane, rather than on their locations alone, as emphasized in classical stability theory. Building on this insight, we elucidate the underlying mechanism of large-amplitude oscillations induced by closely spaced poles even under slight disturbances. We further validate the proposed theoretical framework through the analysis of a representative field case, aiming to resolve existing ambiguities in both academia and industry.

## Closely Spaced Poles-Induced Oscillations Under Persistent Random Disturbances

### *Mechanism of Oscillations Induced by Closely Spaced Poles*

For a linear time-invariant (LTI) system, the total response is the superposition of responses from individual modes. Partial-fraction expansion establishes a direct relationship between modal responses and disturbance inputs, while the residues associated with poles characterize the contribution of each oscillatory mode to the overall response. For an LTI transfer function $F(s)$ with $m$ zeros and $n$ poles where $m \leqslant n$, its partial-fraction expansion is expressed as (*26*):

$$F(s) = K\prod_{j=1}^{m}(s-z_j) \Big/ \prod_{i=1}^{n}(s-p_i) = \frac{c_1}{s-p_1} + \frac{c_2}{s-p_2} + \cdots + \frac{c_n}{s-p_n} \tag{1}$$

where $z_j$ and $p_i$ are the $j$-th zero and $i$-th pole, respectively; $c_i$ is the residue of pole $p_i$. $K$ is the root-locus gain.

Suppose $p_k$ and $p_{k+1}$ ($k \le n-2$) are a pair of complex conjugate poles, and $p_{n-1}$ and $p_n$ are another pair of complex conjugate poles. Then the residues $c_k$ for $p_k$ and $c_{n-1}$ for $p_{n-1}$ can be written as:

$$\begin{cases} c_k = K\prod\limits_{j=1}^{m}(p_k-z_j) \Big/ \prod\limits_{i=1,i\neq k}^{n}(p_k-p_i) \\ c_{n-1} = K\prod\limits_{j=1}^{m}(p_{n-1}-z_j) \Big/ \prod\limits_{i=1,i\neq n-1}^{n}(p_{n-1}-p_i) \end{cases} \tag{2}$$

It can be seen from (2) that the magnitude of the residue associated with a pole is proportional to its distances to all zeros and inversely proportional to its distances to all other poles. Therefore, the residue essentially reflects the relative positions of the pole with respect to all other poles and zeros on the complex plane. In particular, for closely spaced poles without adjacent zeros, the magnitude of their residues is large.

On the other hand, renewable energy sources exhibit inherent volatility, and the associated disturbances manifest as persistent random perturbations (*27-28*). Any continuous input can be decomposed into a superposition of impulses, and the response of an LTI system to a continuous input is the superposition of individual impulse responses, which constitutes the physical interpretation of convolution. Within the framework of partial-fraction expansion, the impulse response corresponding to each partial-fraction term is the time-domain component of that mode. The poles solely determine the oscillation frequency and damping coefficient of the mode, while the magnitude of the residue governs the amplitude scaling of the modal envelope.

When two pairs of complex conjugate poles are sufficiently closely spaced on the complex plane, e.g., $p_k$ and $p_{n-1}$, and $p_{k+1}$ and $p_n$, respectively, we have

$$\begin{cases} p_k - z_j \approx p_{n-1} - z_j \\ p_k - p_{k+1} \approx p_k - p_n \approx p_{n-1} - p_{k+1} \approx p_{n-1} - p_n \\ p_k - p_i \approx p_{n-1} - p_i \, (i \neq k, n-1) \end{cases} \tag{3}$$

Furthermore, when no zeros exist in the vicinity of $p_{k,k+1}$ and $p_{n-1,n}$, the magnitudes of $c_k$, $c_{k+1}$, $c_{n-1}$, and $c_n$ are much larger than those of the residues associated with the remaining poles, and we have

$$\begin{aligned} F(s) &= \frac{c_1}{s-p_1} + \cdots + \frac{c_k}{s-p_k} + \frac{c_{k+1}}{s-p_{k+1}} + \cdots + \frac{c_{n-1}}{s-p_{n-1}} + \frac{c_n}{s-p_n} \\ &\approx \left( \frac{c_k}{s-p_k} + \frac{\overset{*}{c}_k}{s-p_{k+1}} \right) - \left( \frac{c_k}{s-p_{n-1}} + \frac{\overset{*}{c}_k}{s-p_n} \right) \end{aligned} \tag{4}$$

where * denotes complex conjugation.

It can be seen from Eq.（4) that when a high-order system has two pairs of complex conjugate poles sufficiently closely spaced on the complex plane with no adjacent zeros, its transfer function in partial-fraction expansion form can be simplified to include only the partial-fraction terms corresponding to these two pole pairs. The large magnitudes of the residues can lead to high-amplitude oscillations even under small disturbances.

Suppose $p_{k,k+1}=-\sigma_k \pm j2\pi f_k$ and $p_{n-1,n}=-\sigma_{n-1} \pm 2\pi f_{n-1}$. When $p_{k,k+1}$ and $p_{n-1,n}$ are very close in the complex plane, the inverse Laplace transform of F(s), i.e., the unit impulse response, is given by Eq. (5):

$$f(t) = 2\left|c_k\right| e^{-\sigma t}\left(\cos(2\pi f_k t + \theta_0) - \cos(2\pi f_{n-1} t + \theta_0)\right) \tag{5}$$

where $-\sigma_k \approx -\sigma_{n-1} \approx -\sigma$, and $\theta_0$ denotes the initial phase.

As can be seen from Eq. (5), the impulse response contains two frequency components with nearly identical frequencies, equal initial amplitudes and opposite initial phases. Therefore, the time $T$ required to transition from the instant of opposite initial phases to the first in-phase instant (i.e., the peak instant) can be approximately expressed as $T=1/(2|f_k-f_{n-1}|)$. During this process, the envelope of each oscillation mode decays exponentially. Then, with reference to Eq. (5), the amplitude $A_T$ of the composite oscillation waveform formed by the two oscillatory modes at the instant $T$ when they become in-phase for the first time can be expressed as:

$$A_T = 4\left|c_k\right| e^{-\sigma T} \tag{6}$$

### ***characteristics of Oscillations Induced by Closely Spaced Poles***

A simple example is adopted to analyze the characteristics of oscillations induced by closely spaced poles. In Eq. 1, let $m=2$, $n=6$. The system consists of two pairs of closely spaced complex conjugate poles $p_{1,2}=-0.25 \pm j60\pi$ (30.0Hz mode) and $p_{3,4}=-0.20 \pm j60.4\pi$ (30.2Hz mode). There is an additional pair of closely spaced complex-conjugate poles and zeros: $p_{5,6}=-0.03 \pm j40.0\pi$ (20.0Hz mode) and $z_{1,2}=-0.05 \pm j40.6\pi$. Set $K=1.242 \times 10^9$ such that the transfer function achieves unity DC gain. $A_T$ calculated by Eq. (6) is 14382.16, which indicates that an oscillation peak of approximately 14.38 will be produced under an impulse disturbance of 0.001. Figure 1 shows the responses of individual oscillation modes and the overall response of this system under random disturbances.

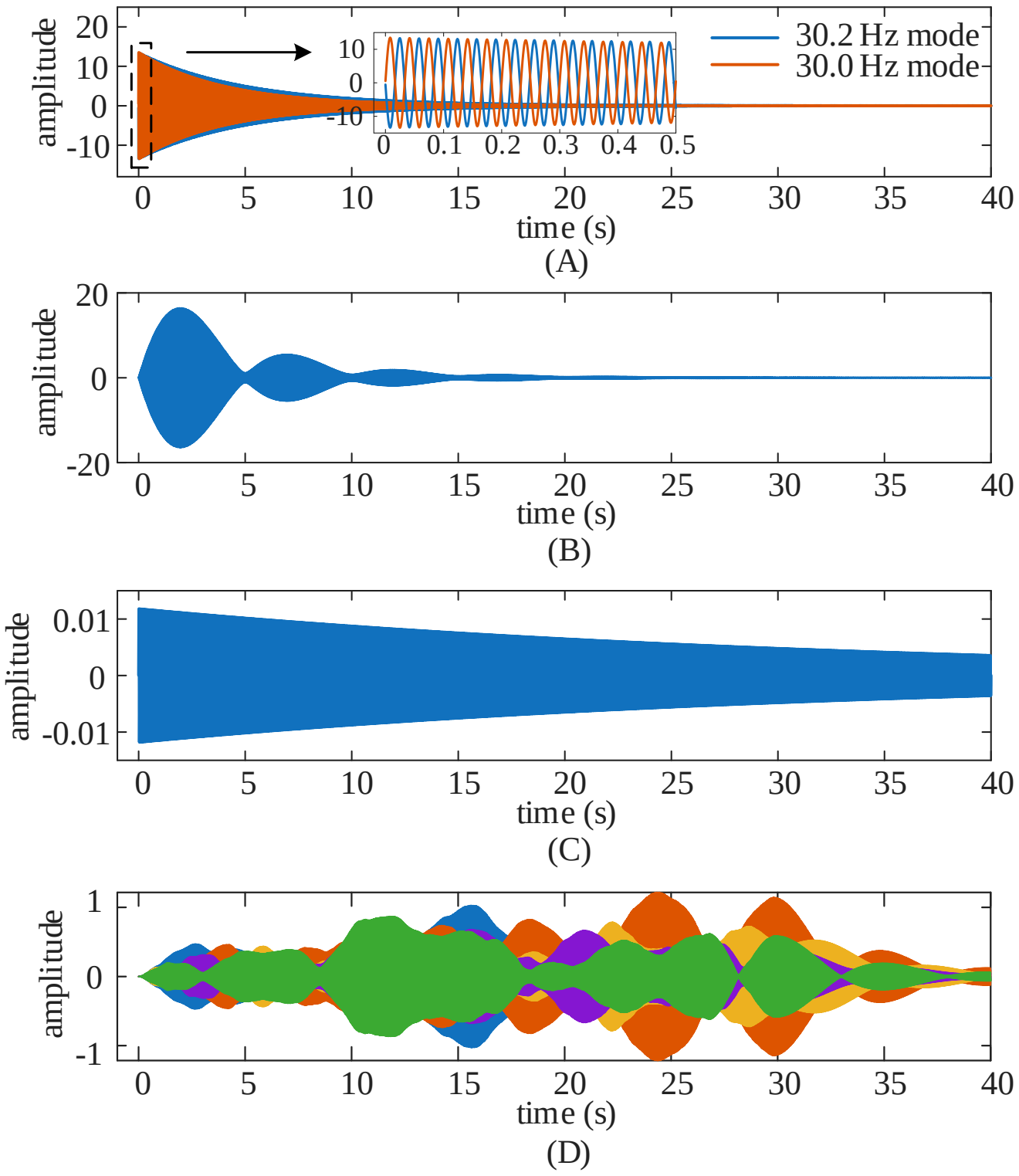

**Fig. 1. Responses to random disturbances for two pairs of closely spaced complex conjugate poles.** (A) depicts the individual responses of the 30.0 Hz and 30.2 Hz oscillation modes under a 0.001 impulse disturbance; (B) shows their combined response; (C) shows the response of the 20.0 Hz mode to the same impulse disturbance; (D) shows the total response under zero-mean Gaussian white noise with a standard deviation of 0.0003, sampled at 1000 Hz and applied for 30 s, with nearly all samples lying within $\pm 0.001$.

As shown in Figs. 1(A) and 1(B), when two pairs of complex conjugate poles are closely spaced, small perturbations can excite high-amplitude oscillations despite the stability of both oscillation modes. In this case, the system has a steady-state DC gain of unity, yet the amplitude of the excited oscillations can be on the order of 10 under a 0.001 impulse disturbance. Another important feature is that although the maxima of both oscillation modes occur at the initial instant, the peak of the total response arises not at the initial instant but at a subsequent instant where their phases coincide. This is because the two modes have equal initial amplitudes, close frequencies, and opposite initial phases. Figure 1(C) indicates that for the 20.0 Hz oscillation mode, although its stability, quantified by the magnitude of the real part of the corresponding pole, is much weaker than those of the 30.0 Hz and 30.2 Hz modes, the excited oscillation amplitude remains low owing to the nearby zeros, indicating no risk of oscillation. This contradicts the conventional understanding of stability-based oscillation analysis, which assumes that oscillation risk is determined by stability. Figure 1(D) further validates the high-amplitude oscillation phenomenon induced by low-amplitude continuous random perturbations. As the perturbation persists, the phase relationship of the two oscillation modes varies continuously, which renders the envelope of the total oscillation curve irregularly fluctuating.

Furthermore, Fig. 1(B) shows that the oscillation peaks at 14.38 near 2.5 s, which agrees well with the calculation result from Eq. (6). While the 30 Hz and 30.2 Hz oscillatory modes exhibit relatively good stability, large-amplitude oscillations emerge due to their close spacing. By contrast, the 20 Hz mode forms a dipole with an adjacent zero and is far less stable, yet it poses no oscillation risk as it is not excitable. Thus, when an oscillatory mode is stable and thus free from spontaneously growing oscillations, the associated oscillation risk under persistent disturbances is dominated by the location of the corresponding pole relative to all other poles and zeros in the complex plane. Therefore, characterizing the pole–zero distribution and elucidating the mechanisms governing this distribution are essential for assessing oscillation risks in renewable-integrated power systems under persistent disturbances.

## Pole-Zero Distribution of the Transfer Function for Grid-Side Converter

The grid-side converter (GSC) injects fluctuating power from wind turbine generators, photovoltaic units, and other sources into the AC grid, serving as a key interface for renewable energy integration and significantly influencing the dynamic behavior of power systems with renewable energy. The typical topology and control strategy for the GSC are depicted in Fig. 2(*16,18,29-30*).

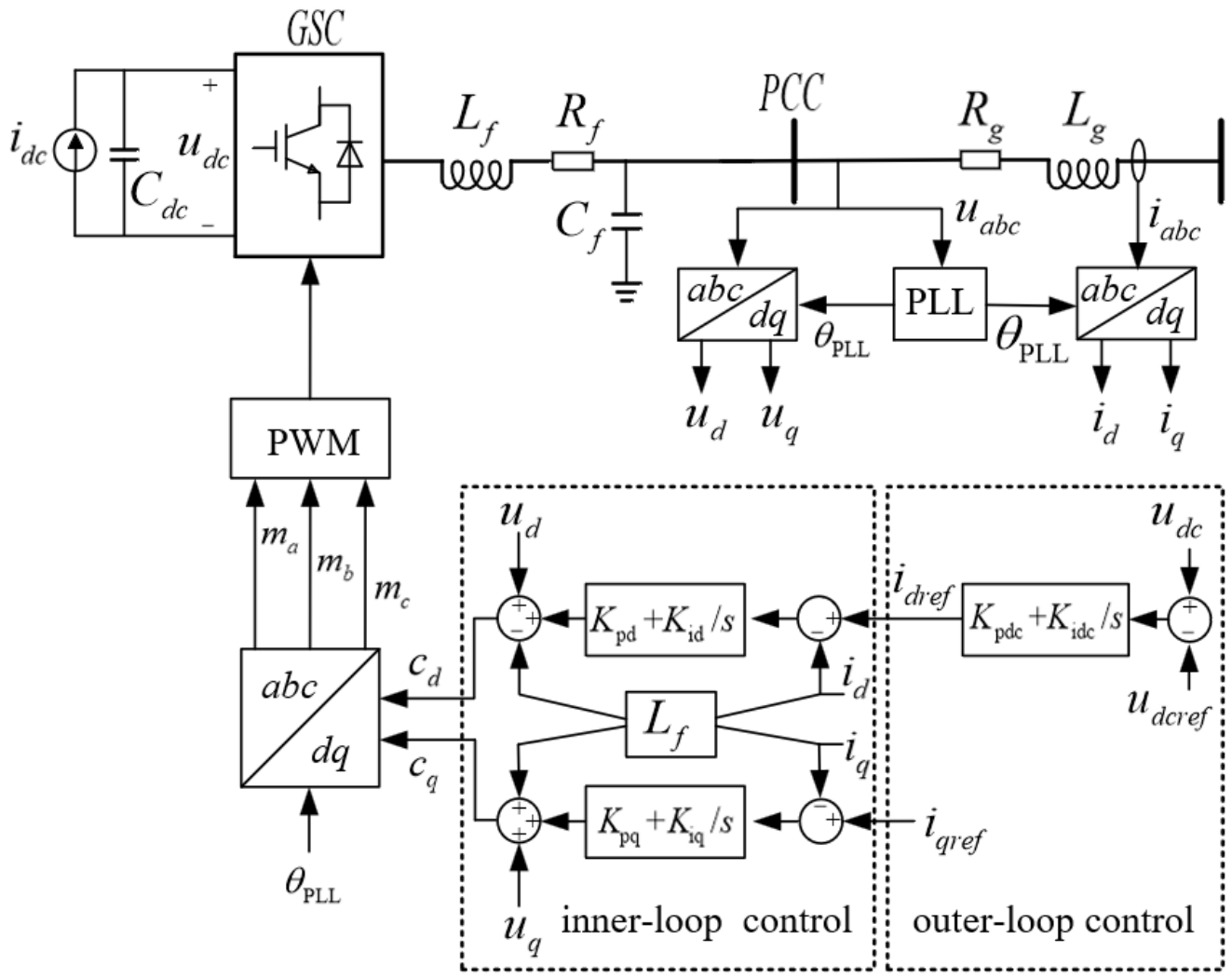

**Fig. 2. Topology and control strategy of the GSC.** $C_{dc}$ denotes the DC-link capacitor. Owing to its buffering and decoupling effects, the power injected into the GSC from the source side can be characterized by the DC current $i_{dc}$ flowing into $C_{dc}$ and the DC voltage $u_{dc}$ across $C_{dc}$. The GSC feeds the injected DC power into the AC grid. $L_f$, $R_f$ and $C_f$ denote the filter inductor, filter resistor and filter capacitor, respectively. $R_g$ and $L_g$ denote the equivalent resistance and inductance of the AC grid, respectively. In this control system, $K_{pdc}$ and $K_{idc}$ are the proportional and integral coefficients for DC voltage outer-loop control. $K_{pd}$ and $K_{id}$ are the proportional and integral coefficients for active current inner-loop control, and $K_{pq}$ and $K_{iq}$ for reactive current inner-loop control. $u_{\mathrm{abc}}$, $u_{\mathrm{d}}$ and $u_{\mathrm{q}}$ represent the point of common coupling (PCC) voltage and its d- and q-axis components, respectively. $i_{abc}$, $i_{\mathrm{d}}$ and $i_{\mathrm{q}}$ denote the currents and their d- and q-axis components (representing active and reactive current components) flowing from the PCC into the AC system, respectively. $\theta_{\mathrm{PLL}}$ denotes the angle output by the phase-locked loop (PLL) for coordinate transformation. The proportional and integral coefficients of the PLL are $K_{pPLL}$ and $K_{iPLL}$, respectively. The reference signals $c_{\mathrm{d}}$ and $c_{\mathrm{q}}$ generated by the controller undergo coordinate transformation to produce PWM signals $m_{\mathrm{a}}$, $m_{\mathrm{b}}$ and $m_{\mathrm{c}}$ for driving the GSC.

With the DC current $i_{dc}$ injected into the GSC as the input and the active current $i_d$ flowing into the grid as the output, the transfer function model of the GSC grid-connected system and its control system shown in Fig. 2 is established. This system exhibits five oscillation modes, listed as follows:

1. The DC voltage outer-loop mode, corresponding to a pair of complex conjugate poles. This mode shows high parameter sensitivity with respect to the DC capacitor $C_{dc}$, the grid inductance $L_g$, and the outer-loop control parameters $K_{pdc}$ and $K_{idc}$.

2. The active-current inner-loop mode, corresponding to two negative real poles with large magnitudes. These two poles show high parameter sensitivity with respect to the filter inductance $L_f$ and the control parameters $K_{pd}$ and $K_{id}$. A real zero is located near the pole with the smaller magnitude.

3. The reactive-current inner-loop mode, corresponding to a pair of complex conjugate poles. These two poles show high parameter sensitivity with respect to the filter inductance $L_f$ and the control parameters $K_{pq}$ and $K_{iq}$. A pair of complex conjugate zeros lies close to them.

4. The PLL mode, corresponding to a pair of complex conjugate poles. These two poles show high parameter sensitivity with respect to $K_{pPLL}$ and $K_{iPLL}$. A pair of complex conjugate zeros lies close to them.

5. The high-frequency mode, corresponding to two pairs of complex conjugate poles. These two pairs of poles show high parameter sensitivity with respect to the grid inductance $L_g$ and the filter capacitor $C_f$. It also has a pair of complex conjugate zeros with an imaginary part equal to the parallel resonant frequency of $L_g$ and $C_f$; this pair is the blocking zero originating from their parallel resonance.

Thus, in the mid- and low-frequency range, only the pair of complex conjugate poles associated with the DC voltage outer-loop mode has no nearby zeros. In other words, only this pair of complex conjugate poles may approach the poles corresponding to other oscillation modes of the system on the complex plane, thereby inducing large-amplitude oscillations under small disturbances. All remaining poles of the transfer function, such as those corresponding to the phase-locked loop (PLL) mode and current inner-loop mode, are paired with nearby zeros to form pole–zero dipoles, and thus pose no risk of oscillations associated with closely spaced poles.

## Closely Spaced Poles-Induced Oscillations in a Wind-Thermal-Bundled Power System

### *Network Topology and Oscillation Phenomena of the Hami Power System*

In 2015, more than 130 oscillation events occurred in the Hami power grid in Xinjiang, China. A typical event took place on July 1, 2015. The grid topology at that time is illustrated in Fig. 3.

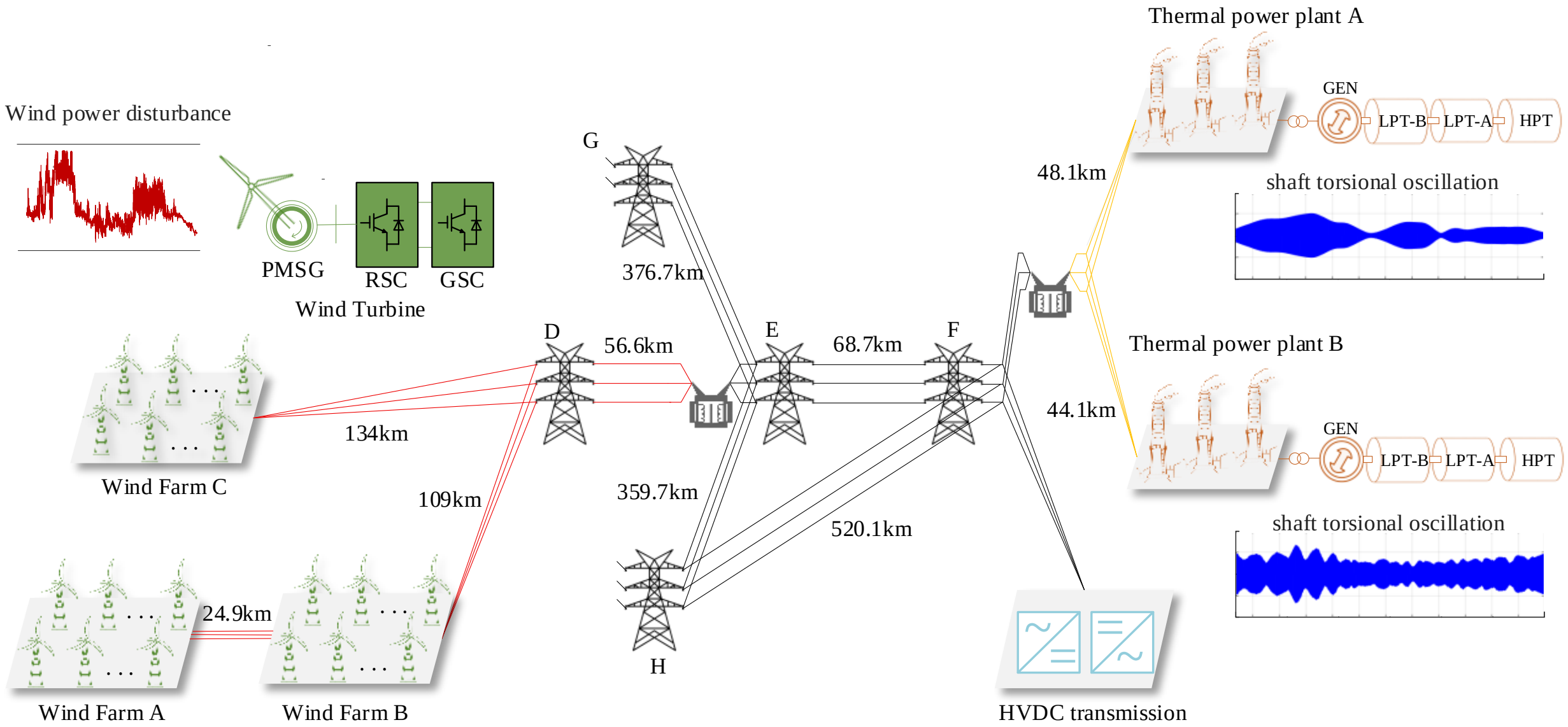

**Fig. 3. Schematic of the Hami power system during the oscillation event on July 1, 2015.** Wind Farms A, B and C have a total capacity of approximately 1500 MW and are mainly equipped with 1.5 MW wind turbines. Each wind turbine consists of a permanent magnet synchronous generator (PMSG), a rotor-side converter (RSC), and a GSC. The RSC converts the AC power generated by the PMSG into DC power, which is then fed into the GSC. They are connected to Substation D through 220 kV double-circuit transmission lines of 24.9 km, 109 km and 134 km. The wind power is then transmitted 56.6 km to Substation E for integration into the 750 kV main grid. Two thermal power plants are connected to 750 kV Substation F via 500 kV double-circuit lines of 48.1 km and 44.1 km, respectively. Plant A consists of three 660 MW turbine-generator units, and Plant B consists of two 660 MW turbine-generator units. A ±800 kV high-voltage direct current (HVDC) project at Substation F interconnects the local grid with the Central China Power Grid. The shafting of the thermal power unit consists of a high-pressure turbine (HPT), low-pressure turbine A (LPT-A), low-pressure turbine B (LPT-B), and the generator (GEN). The torsional mode frequencies of the shaft system at Power Plant A are as follows: Mode 1: 15.4 Hz; Mode 2: 25.3 Hz; Mode 3: 30.7 Hz. Those of Power Plant B are: Mode 1: 18.3 Hz; Mode 2: 31.3 Hz; Mode 3: 39.5 Hz.

On July 1, 2015, sustained oscillations occurred in the Hami power system from 9:45 to 13:30. The oscillations propagated widely throughout the grid, with both wind farms and thermal power units participating in the oscillations. Analysis of the phasor measurement unit (PMU) recordings showed that the power oscillation frequency drifted with time, ranging from 27 to 33 Hz. When the oscillation frequency swept across the torsional frequencies of the shaft systems of thermal power units, high-amplitude torsional vibrations were excited. Figure 4(A) shows the high-pressure turbine speed deviation curves recorded by the Torsional Stress Relay (TSR) during Mode 2 shaft-system torsional oscillations of two units at Thermal Power Plant B, from 11:48:21 to 11:49:20 on July 1, 2015. Figure 4(B) presents the high-pressure turbine speed deviation curves during Mode 3 shaft-system torsional oscillations of three units at Thermal Power Plant A merely two minutes later, from 11:51:21 to 11:52:20.

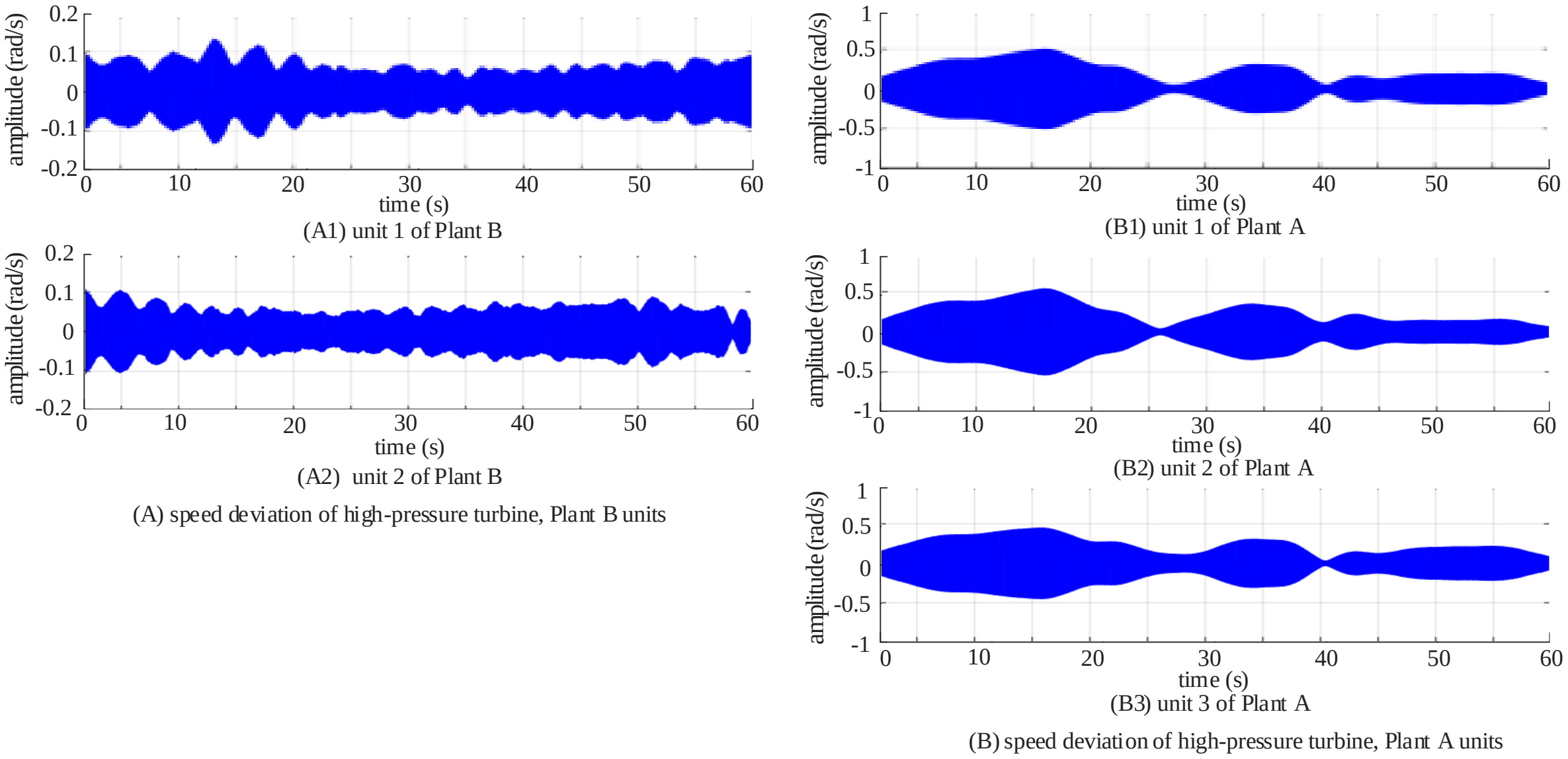

**Fig. 4 Recorded speed deviations of shaft-system torsional oscillations in thermal power plants.** The oscillations were observed on the 220 kV wind-farm outgoing lines, 750 kV main grid lines, and 500 kV thermal-power-plant outgoing lines. It is worth noting that PMU measurements show the amplitudes of oscillating power on 220 kV, 750 kV and 500 kV lines during the oscillation: 8.8 MW (220 kV Line D–E), 3.4 MW (750 kV Line E–F), 2.44 MW (500 kV Line F–Power Plant A), 1.2 MW (500 kV Line F–Power Plant B), 0 MW (750 kV Line E–G, Line E–H and Line F–H), and 0 MW for the HVDC. These values demonstrate that the oscillation is confined to the wind-thermal bundled system without spreading to the external grid, and the oscillating power accounts for less than 1% of the system rated power, meaning the oscillation is within the linear range. High-amplitude shaft-system torsional oscillations occurred at both Power Plant A and Power Plant B, with speed deviations reaching 0.5 rad/s and 0.12 rad/s, respectively, and inducing shaft fatigue damage. Spectral analysis reveals that the speed deviation curve of Plant A has two closely spaced frequency components of 30.5 Hz and 30.7 Hz, while that of Plant B has two closely spaced components of 31.0 Hz and 31.3 Hz.

## *Mechanism and Typical Scenarios of Closely Spaced Poles-Induced Oscillations in the Hami Power System*

A transfer function model of the wind-thermal-bundled power system in Fig. 3 is developed with the DC current $i_{dc}$ injected from the wind turbines to the GSC as the input and the high-pressure turbine speed of the thermal unit as the output. The model includes the wind farms, transmission lines, and thermal generating units, all participating in the oscillation. The pole-zero distribution of the transfer function reveals that the poles associated with the torsional mode remain nearly fixed on the complex plane, as the mode is governed mainly by the mechanical parameters of the shaft system. By contrast, the poles of the GSC grid-connected system migrate with varying operating conditions. When the poles of the DC voltage outer-loop mode, with no zeros present in their vicinity, approach the torsional-mode poles, the residue magnitude of the torsional-mode poles increases significantly**.**

Figure 5(A) plots the three-dimensional distribution of the residue magnitude of the poles for torsional mode 3 of the shaft system at Power Plant A, with the high-pressure turbine speed deviation of Plant A as the transfer function output, wind turbine power of 0.1–0.3 per unit (p.u.), and 600–800 grid-connected wind turbines; Fig. 5(B) gives the corresponding distribution for torsional mode 2 of the shaft system at Power Plant B, taking the high-pressure turbine speed deviation of Plant B as the output, with the same wind power range and 550–700 grid-connected wind turbines.

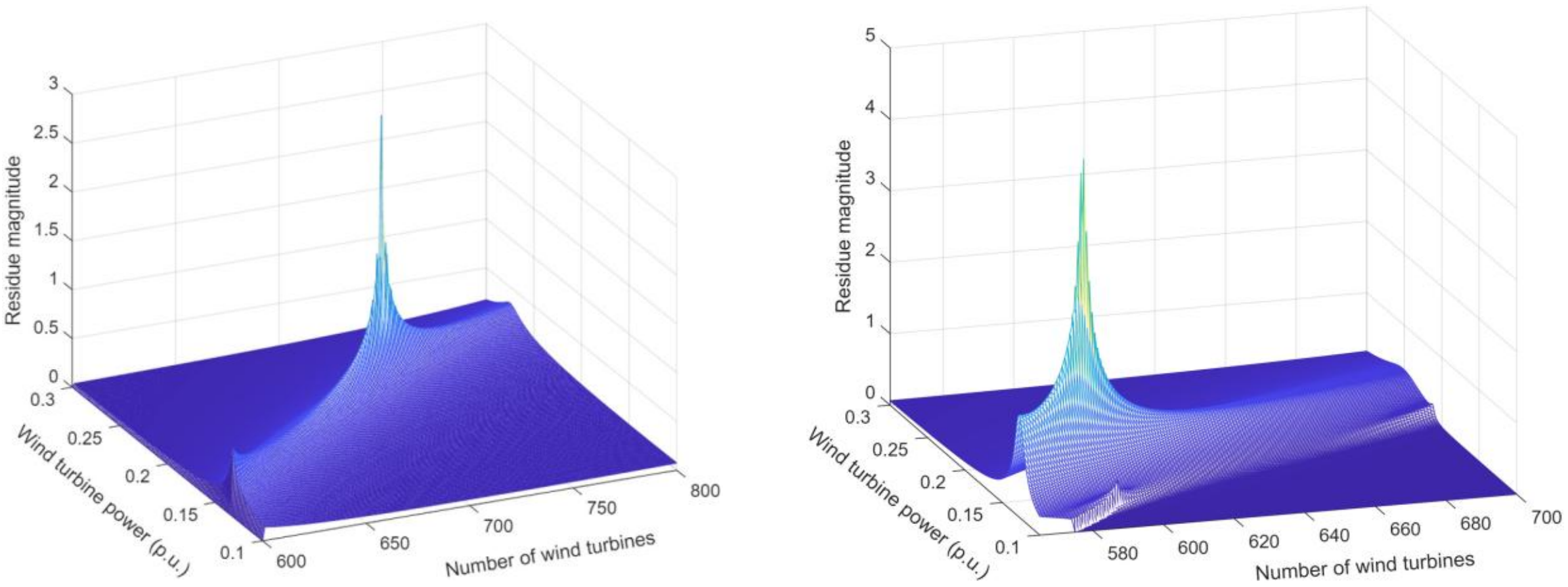

(A) (B)

**Fig. 5 Three-dimensional distributions of residue magnitudes for torsional mode 3 of Plant A and torsional mode 2 of Plant B versus the number and power output of wind turbines.** It should be noted that the transfer function is formulated in per-unit values, and the corresponding disturbance input and speed output are also in per-unit form. The peak magnitude of the residues shown in the figure ranges from 3 to 5. When converted to physical values by multiplying by the rated fundamental angular frequency $100\pi$ rad/s, the resulting values reach the order of $10^3$.

As shown in Fig. 5(A), the residue magnitude of the poles for torsional mode 3 of the shaft system at Power Plant A is high in a narrow region, surging to the order of $10^3$ at 0.2–0.25 p.u. wind turbine power and 680–690 grid-connected wind turbines. This indicates that minor wind turbine power disturbances can excite high-amplitude torsional mode 3 oscillations. Similarly, the residue magnitude of the poles for torsional mode 2 of Power Plant B (Fig. 5(B)) peaks in a narrow region at 0.15–0.2 p.u. wind power and 590–600 grid-connected wind turbines, indicating that minor disturbances may excite high-amplitude torsional mode 2 oscillations. The above analysis reveals that the torsional oscillation observed in the Hami power system arises because, under specific operating conditions, the poles associated with the GSC-dominated DC voltage outer-loop mode and those of the thermal power plant torsional mode form a pair of closely spaced poles on the complex plane.

## Conclusion

In conventional power systems, disturbances are discrete and instantaneous, such as routine switching operations, faults, and fault clearing. Classical stability-oriented analysis methods focus solely on the free oscillation stage in the post-disturbance period. The locations of the poles associated with an oscillation mode on the complex plane, i.e., stability, only determine the decay rate of free oscillations. For power systems with integrated renewable energy sources under persistent disturbances, the oscillation risk is dominated by the relative positions between the poles corresponding to the oscillation mode and all other poles and zeros on the complex plane. This is counter to the perception that oscillation risk is solely determined by pole locations. The oscillation mechanism revealed in this paper characterizes the dynamic response of oscillation modes to disturbances and differs fundamentally from the mechanisms described by established oscillation theories; accordingly, we term this phenomenon stimulated oscillations. In spite of this, for both conventional and renewable energy integrated power systems, stability remains a fundamental prerequisite for secure power system operation. We aim to demonstrate that the classical stability-based oscillation analysis framework is not invalid. Rather, it becomes inapplicable for oscillation risk analysis of renewable-integrated power systems under persistent disturbances.

Oscillations induced by closely spaced poles associated with the GSC can only originate from the DC voltage outer loop. Since the poles of the PLL mode and current inner-loop modes have nearby zeros, the configuration of closely spaced poles without adjacent zeros cannot be formed. This stands in sharp contrast to stability-based oscillation analysis, which focuses on oscillation risks caused by the instability of PLL and current inner-loop modes. Practical examples of oscillations induced by closely spaced poles also exist in other renewable-integrated power systems, such as those with wind farms integrated via flexible HVDC. Although the pole–zero distribution patterns and oscillation scenarios may differ, the analysis method proposed in this paper remains applicable.

Driven by the global energy transition, the large-scale integration of wind and photovoltaic generation, characterized by inherent variability, increases the risk of oscillations under persistent disturbances. This work establishes a new paradigm for oscillation risk analysis in power systems with high renewable penetration. Moreover, oscillations arising from persistent load-side disturbances represent a significant present and future challenge, exemplified by oscillations induced by data center load fluctuations; the findings of this work may also provide insights into the analysis of such oscillations.

# Methods

## ***Pole-zero distribution characteristics and mechanism of the GSC for PMSG-Based wind turbines***

### *A. Pole-Zero Distribution Characteristics of the GSC for PMSG-Based Wind Turbines*

As shown in Fig. S1, a PMSG-based wind turbine consists of a wind rotor, a PMSG, a rotor-side converter (RSC), a GSC, a DC-link capacitor $C_{\mathrm{dc}}$, a filter inductor $L_{\mathrm{f}}$, a filter resistor $R_{\mathrm{f}}$, and a filter capacitor $C_{\mathrm{f}}$. $L_{\mathrm{g}}$ and $R_{\mathrm{g}}$ represent the grid inductor and the grid resistor, respectively. Due to the buffering and decoupling effect of the DC-link capacitor between the RSC and the GSC, the RSC and the generator-side subsystem (including the wind rotor, PMSG) can be equivalent to a DC current $i_{\mathrm{dc}}$ to characterize the power generated by the wind turbine. The topology and control strategy for the GSC of a PMSG-based wind turbine are depicted in Fig. 2.

A transfer function model is developed for the electrical and control system shown in Fig. 2, where the DC current $i_{\mathrm{dc}}$ is selected as the input and the d-axis grid current $i_{\mathrm{d}}$ is taken as the output. The resulting transfer function has 12 poles: two associated with the $L_{\mathrm{g}}$ inductor current; two associated with the $C_{\mathrm{f}}$ capacitor voltage; two associated with the $L_{\mathrm{f}}$ inductor current; two arising from the PLL dynamics, including the PI controller and the angular velocity-to-angle integration block; one corresponding to the dynamics of the $C_{\mathrm{dc}}$ DC-link capacitor voltage; one associated with the DC-voltage outer loop; and two introduced by the active- and reactive-current inner loops. In the system shown in Fig. S1, the rated capacity $S_B$ of the GSC for the PMSG-based wind turbine is 1.58 MVA. The rated grid voltage $u_B$ and rated DC voltage $u_{dcB}$ are 0.69 kV and 1.2 kV, respectively. A set of typical parameters of the GSC grid-connected system are listed in Table S1.

Figure S2 presents the pole-zero map of the transfer function of the GSC grid-connected system. Due to the conjugate symmetry of poles and zeros about the real axis, fig. S2 highlights the region near the real axis and the positive imaginary half-plane.

Table S2 lists the poles and zeros of the transfer function of the GSC grid-connected system.

As shown in fig. S2 and Table S2, the GSC grid-connected system exhibits five types of oscillation modes, each with its respective poles and zeros as follows:

1. The DC voltage outer-loop mode corresponds to a pair of complex conjugate poles $p_{1,2}$. This mode shows high parameter sensitivity with respect to the DC capacitor $C_{dc}$, the grid inductance $L_g$, and the outer-loop control parameters $K_{pdc}$ and $K_{idc}$.

2. The active-current inner-loop mode corresponds to two negative real poles with large magnitudes, $p_3$ and $p_4$. These two poles show high parameter sensitivity with respect to the filter inductance $L_f$ and the control parameters $K_{pd}$ and $K_{id}$. A real zero $z_1$ is located near the pole with the smaller magnitude, $p_4$.

3. The reactive-current inner-loop mode corresponds to a pair of complex conjugate poles $p_{5,6}$. This pair of poles shows high parameter sensitivity with respect to the filter inductance $L_f$ and the control parameters $K_{pq}$ and $K_{iq}$. A pair of complex conjugate zeros $z_{2,3}$ lies close to them.

4. The PLL mode corresponds to two negative real poles, $p_7$ and $p_8$, which may become a pair of complex conjugate poles under certain parameter conditions. These two poles exhibit high sensitivity to $K_{pPLL}$ and $K_{iPLL}$. Two real zeros, $z_4$ and $z_5$, are located close to the corresponding poles and undergo a similar transition to a pair of complex conjugate zeros.

5. The high-frequency mode corresponds to two pairs of complex conjugate poles, $p_{9,10}$ and $p_{11,12}$. These two pairs of poles show high parameter sensitivity with respect to the grid inductance $L_g$ and the filter capacitor $C_f$. This mode also has a pair of complex conjugate zeros $z_{6,7}$ with an imaginary part equal to the parallel resonant frequency of $L_g$ and $C_f$; this pair is the blocking zero originating from their parallel resonance.

In addition, an isolated zero $z_8$ exists.

The preceding analysis examines the pole-zero distribution characteristics at an SCR of 1.25. The results show that even under extremely weak grid conditions, only the vicinity of the pole associated with the DC voltage outer-loop mode is devoid of zeros in the low- and mid-frequency range. Trajectory analysis shows that, even as SCR varies over this wide range from 1.25 to 6.0, only the pole associated with the DC voltage outer-loop mode has no nearby zeros. As the grid inductance $L_g$ gradually decreases from 0.80 p.u., corresponding to an increase in the SCR from 1.25 to 6.0, the pole-zero trajectories of the GSC grid-connected system are illustrated in Fig. S3. Over this wide range of SCR, poles $p_3$, $p_4$, $p_7$, $p_8$ and zeros $z_1$, $z_4$, $z_5$ remain unchanged in location and are marked directly in the main plot; the trajectories of the remaining poles and zeros are shown in subplots (A), (B), and (C), respectively. Owing to the complex-conjugate symmetry of poles and zeros with respect to the real axis, only the upper half of the complex plane and the region near the real axis are plotted in the main figure and all subplots.

Another factor that significantly affects the coupling strength of the d- and q-axis components is the PLL bandwidth. Figure S4 shows the pole-zero trajectories as the PLL bandwidth increases gradually from 5 Hz to 25 Hz, with the short-circuit ratio fixed at 1.25 and all other parameters unchanged. It can be observed from Fig. S4 that as the PLL bandwidth increases, the poles $p_{5,6}$ and zeros $z_{2,3}$ associated with the q-axis current inner-loop mode move upward simultaneously on the complex plane and keep approaching each other. The poles $p_{7,8}$ and zeros $z_{4,5}$ of the PLL mode (where both the corresponding poles and zeros of the PLL mode are complex conjugate pairs) move to the upper-left and also keep approaching each other. In addition, the poles $p_{1,2}$ corresponding to the DC voltage outer-loop mode and the poles $p_{3,4}$ together with zero $z_1$ associated with the active current inner-loop mode remain stationary.

The above results reveal that, for different SCR values and PLL bandwidths, among the modes of the transfer function of the GSC grid-connected system, only the poles corresponding to the DC voltage outer-loop mode have no adjacent zeros. This observation also holds when other parameters are varied, although the corresponding results are omitted due to space constraints. This pole-zero distribution is not coincidental; its underlying mechanism is analyzed below.

## *B. Pole-Zero Distribution Mechanism of the GSC for PMSG-Based Wind Turbines*

Figure S5 shows the transfer-function block diagram for the active current inner-loop control. (All analyses below adopt the per-unit system, with per-unit symbols omitted. $\omega_{\mathrm{B}}$ denotes the rated angular frequency, which equals $100\pi$ (rad/s) for a 50Hz system.) The transfer function corresponding to the active current inner-loop control, $G_{id}$, is:

$$G_{id} = \frac{K_{pd}\omega_B s + K_{id}\omega_B}{L_f s^2 + \omega_B \left(R_f + K_{pd}\right)s + \omega_B K_{id}} \tag{7}$$

It can be seen from the numerator of Eq. (7) that $G_{id}$ has a zero at $-K_{id}/K_{pd}=-133.33$, denoted as $z_1$ in Table S2. Substituting the relevant parameters in Table S1 into the denominator of Eq. (7) yields two poles at -925.44 and -143.79, denoted as $p_3$ and $p_4$. Moreover, pole $p_4$ is located close to zero $z_1$, approximately forming a dipole (the distance between the pole and zero is much smaller than the distance from the pole to the origin). Consequently, the dynamic response of the active current inner loop can be regarded as being dominated solely by pole $p_3$, meaning the active current inner loop can be equivalent to a controlled current source with a small time constant.

Figure S6 presents the block diagram of the transfer function for the DC voltage outer loop, where the active current inner loop is represented by pole $p_3$. The closed-loop transfer function $G_{udc}$ of the DC voltage outer-loop control is derived as:

$$G_{udc} = \frac{-K_{pdc}\omega_B p_{12}s - K_{idc}\omega_B p_{12}}{C_{dc}s^3 - C_{dc}p_{12}s^2 - K_{pdc}\omega_B p_{12}s - K_{idc}\omega_B p_{12}} \tag{8}$$

From the numerator of Eq. (8), $G_{udc}$ contains a zero located at $-K_{id}/K_{pd}=-133.33$, denoted as $z_1$. The denominator of Eq. (8) yields one real pole at -910.71, namely pole $p_3$, and a pair of complex conjugate poles $-2.47 \pm 38.03i$, whose values are close to poles $p_{1,2}$. The discrepancy arises because Eq. (8) neglects the grid-connected inductor $L_g$ and the resulting coupling between the d- and q-axis components. Nevertheless, Eq. (8) captures the dominant effects of the DC capacitor $C_{dc}$ and the outer-loop controller parameters $K_{idc}$ and $K_{pdc}$ on the oscillation modes.

The closed-loop transfer function $G_{PLL}$ corresponding to the PLL can be expressed as:

$$G_{PLL} = \left(K_{pPLL}s + K_{iPLL}\right) \big/ \left(s^2 + K_{pPLL}s + K_{iPLL}\right) \tag{9}$$

By substituting the relevant parameters from Table S1, two real poles, −43.03 and −6.97, which correspond to $p_7$ and $p_8$ in Table S2, are obtained. The zeros $z_4$ and $z_5$ in Table S2, which are located close to $p_7$ and $p_8$ respectively, cannot be directly obtained from Eq. (9). This is because, unlike the active-current inner loop and DC voltage outer loop that lie in the forward path, the PLL is situated in the feedback path. A detailed analysis is provided in the following discussion.

Similar to Eq. (7), the closed-loop transfer function $G_{iq}$ for the reactive current inner loop is given by:

$$G_{iq} = \frac{K_{pq}\omega_B s + K_{iq}\omega_B}{L_f s^2 + \omega_B\left(R_f + K_{pq}\right)s + \omega_B K_{iq}} \tag{10}$$

Eq. (10) yields a pair of complex conjugate poles, $-115.19 \pm 87.61i$, which correspond to poles $p_{5,6}$ in Table S2. The discrepancy arises because Eq. (10) neglects the inductor $L_g$ and the resulting d-q-axis coupling. Likewise, the zeros $z_{2,3}$ in Table S2, which are close to $p_{5,6}$, cannot be directly calculated from Eq. (10), as the reactive current inner loop lies in the feedback path.

The following analysis explains why the poles associated with the PLL and reactive-current inner loop, which are located in the feedback path, generally have nearby zeros and poles. For a feedback control system consisting of a forward path G(s) and a feedback path H(s), G(s) and H(s) can be expressed in pole-zero-gain form:

$$\begin{cases} G(s) = K_G \prod\limits_{jG=1}^{m_G} \left(s - z_{jG}\right) \Big/ \prod\limits_{iG=1}^{n_G} \left(s - p_{iG}\right) \\ H(s) = K_H \prod\limits_{jH=1}^{m_H} \left(s - z_{jH}\right) \Big/ \prod\limits_{iH=1}^{n_H} \left(s - p_{iH}\right) \end{cases} \tag{11}$$

where $K_G$ denotes the root-locus gain of G(s), and $z_{jG}$ and $p_{iG}$ are the jG-th zero and iG-th pole of G(s), respectively. $K_H$ is the root-locus gain of H(s), and $z_{jH}$ and $p_{iH}$ are the jH-th zero and iH-th pole of H(s), respectively. Then the transfer function $\Phi(s)$ of the feedback control system can be written as:

$$\Phi(s)=\frac{G(s)}{1+G(s)H(s)}=\frac{K_G\prod_{jG=1}^{m_G}(s-z_{jG})\prod_{iH=1}^{n_H}(s-p_{iH})}{\prod_{iG=1}^{n_G}(s-p_{iG})\prod_{iH=1}^{n_H}(s-p_{iH})+K_GK_H\prod_{jG=1}^{m_G}(s-z_{jG})\prod_{jH=1}^{m_H}(s-z_{jH})} \tag{12}$$

The numerator of Eq. (12) indicates that the zeros of $\Phi(s)$ include not only the zeros of G(s) but also the poles of H(s). The denominator of Eq. (12) shows that the poles of $\Phi(s)$ are jointly determined by the gains, zeros, and poles of both G(s) and (H(s).

The GSC is essentially a feedback control system. The DC voltage outer loop and its controlled active-current inner loop constitute the forward-path transfer function, while the PLL and reactive-current inner loop correspond to the feedback-path transfer function. Variations in the active current output from the forward path induce fluctuations in $\theta_{\text{PLL}}$. The variation of $\theta_{\text{PLL}}$ is small, and its sine acts on the reactive current feedback, resulting in weak feedback, i.e., a small value of $K_H$ in Eq. (12). Moreover, for the GSC, $m_G<n_G$ and $m_H<n_H$ hold. Accordingly, the denominator polynomial in Eq. (12) can be approximated as:

$$\prod_{iG=1}^{n_G}(s-p_{iG})\prod_{iH=1}^{n_H}(s-p_{iH})+K_GK_H\prod_{jG=1}^{m_G}(s-z_{jG})\prod_{jH=1}^{m_H}(s-z_{jH})=\prod_{iG=1}^{n_G}(s-p_{iG}^{'})\prod_{iH=1}^{n_H}(s-p_{iH}^{'}) \tag{13}$$

where $p'_{iG}$ is very close to $p_{iG}$, and $p'_{iH}$ is very close to $p_{iH}$ on the complex plane. Substituting Eq. (13) into Eq. (12) yields:

$$\Phi(s)=\frac{K_G\prod_{jG=1}^{m_G}(s-z_{jG})\prod_{iH=1}^{n_H}(s-p_{iH})}{\prod_{iG=1}^{n_G}(s-p_{iG}^{'})\prod_{iH=1}^{n_H}(s-p_{iH}^{'})} \tag{14}$$

Eq. (14) indicates that under weak feedback conditions, for the forward-path transfer function G(s), the zeros of G(s) coincide with those of Φ(s), and the poles of G(s) approximately become the poles of Φ(s). For the feedback-path transfer function H(s), its poles serve as the zeros of Φ(s) and also approximately become the poles of Φ(s). In other words, for a closed-loop feedback control system under weak feedback, the poles associated with the feedback-path transfer function generally have nearby zeros. Therefore, in grid-connected GSC, the poles corresponding to the PLL and the reactive current inner loop, which form the feedback-path transfer function, are typically accompanied by nearby zeros.

The physical implication of the zero-pole distribution rule for the grid-connected GSC is that neither the current inner loops nor the PLL exhibit apparent external dynamic behavior. The external characteristics are mainly dominated by external electrical parameters such as the DC capacitor $C_{dc}$ and the system inductor $L_g$, as well as the DC voltage outer-loop control parameters $K_{pdc}$ and $K_{idc}$. The above analysis reveals that, excluding high-frequency modes, among the transfer functions of the GSC grid-connected system, only the poles associated with the DC voltage outer-loop mode have no adjacent zeros. That is, only the poles of this oscillation mode may approach the poles of certain oscillation modes from other power-system components, thereby triggering high-amplitude oscillations under small disturbances.

## ***Analysis of pole-zero distribution characteristics and reproduction of oscillation phenomena of the Hami wind–thermal bundled power system***

### *A. Pole-zero loci of the Hami wind–thermal bundled power system*

The Hami wind–thermal bundled power system in Fig. 3 is appropriately simplified and equivalenced, yielding the system in Fig. S7. A transfer function model is developed for the wind–thermal bundled grid-connected power system shown in Fig. S7, with the DC current $i_{dc}$ injected by the wind turbine into the GSC as the input and the high-pressure turbine speed of the thermal unit as the output. Figure S8 shows the distribution and moving loci of the dominant poles and zeros on the complex plane, with the high-pressure turbine speed signal of thermal plant A as the output. In this case, the power of the wind turbine is kept at 0.2 p.u., and the number of grid-connected wind turbines gradually increases from 660 to 710. In the figure, “×” denotes poles and “o” denotes zeros.

The poles corresponding to torsional oscillation modes 1 and 2 of thermal power plant A (M1PA and M2PA) remain approximately constant at $-0.22 \pm j96.9$ and $-0.398 \pm j159$, respectively. The imaginary parts of the pole pair associated with torsional oscillation mode 3 (M3PA) stay approximately constant at $\pm j193$, while the poles move along the locus labeled $(1') - (2') - (3') - (4') - (5') - (6')$ in the figure. The poles associated with the DC voltage outer-loop oscillation mode (DCOM) move along the locus labeled $(1) - (2) - (3) - (4) - (5) - (6)$. Since conjugate poles are symmetric about the real axis, only one branch is plotted: all the above poles are marked in the upper half of the complex plane. The poles corresponding to the three torsional oscillation modes of thermal power plant B (M1PB, M2PB and M3PB) are $-0.062 \pm j115$, $-0.115 \pm j198$, and $-0.276 \pm j248$, which are marked in the lower half of the complex plane. In addition, there are two other pairs of complex conjugate poles: $-1.01 \pm j9.81$ and $-0.0846 \pm j4.76$. Eigenvector analysis reveals that they correspond to the inter-machine oscillation mode (IMOM) between the units of plant A and plant B and the machine–grid oscillation mode (MGOM) of the thermal units interacting with the power grid, respectively.

The poles associated with the three torsional oscillation modes of thermal power plant B are all accompanied by nearby zeros. This is because the transfer function is defined with the speed signal of thermal power plant A as its output, in which torsional modes of thermal power plant B are not observable. Consequently, the poles corresponding to the torsional oscillation modes of thermal power plant B are necessarily accompanied by nearby zeros in this transfer function. Conversely, when the transfer function is defined with the speed signal of thermal power plant B as the output, the poles associated with the torsional oscillation modes of thermal power plant A are necessarily accompanied by nearby zeros.

As shown in Fig. S8, the migration loci of the pole associated with the DC voltage outer-loop mode of the wind turbine generator and that corresponding to torsional oscillation mode 3 of thermal power plant A are described as follows:

1) As the number of grid-connected wind turbine generators increases from 660 to 670 and then to 680, the pole associated with the DC voltage outer-loop mode moves rightward from its initial position (1) to (2) and then to (3), gradually approaching the pole corresponding to torsional oscillation mode 3 of thermal power plant A. During this process, the pole corresponding to torsional oscillation mode 3 of thermal power plant A moves rightward from its initial position $(1')$ to $(2')$ and then to $(3')$, reducing the tendency for them to approach each other.

2) As the number of grid-connected wind turbine generators further increases to 690, the pole associated with the DC voltage outer-loop mode crosses the pole corresponding to torsional oscillation mode 3 of thermal power plant A and reaches (4). At this point, the pole corresponding to torsional oscillation mode 3 of thermal power plant A moves leftward to $(4')$ to reduce the tendency for the two poles to approach each other. Torsional oscillation modes are governed by the mechanical parameters of the shaft system, and their corresponding poles do not undergo large variations in the complex plane. As the pole associated with the DC voltage outer-loop mode continues to move rightward, the pole corresponding to torsional oscillation mode 3 shifts in the reverse direction at a certain critical value to reduce the tendency for the two poles to approach each other.

3) As the number of grid-connected wind turbine generators further increases to 700 and then 710, the pole associated with the DC voltage outer-loop mode continues to move rightward to (5) and (6), gradually moving away from the pole corresponding to torsional oscillation mode 3 of thermal power plant A. During this process, the pole corresponding to torsional oscillation mode 3 of thermal power plant A shifts rightward to ($5'$) and ($6'$). That is, as the pole associated with the DC voltage outer-loop mode moves progressively away, the pole corresponding to torsional oscillation mode 3 of thermal power plant A gradually returns to its initial position.

The pole repulsion phenomenon described in the foregoing analysis has been clearly illustrated by open-loop modal resonance theory and self-resonance theory (*31-38*). However, the oscillation mechanism described by open-loop modal resonance theory arises from the inverse separation of closely spaced poles, which reduces the damping of the rightward-moving pole or leads to unstable oscillations. Therefore, oscillation mechanism analysis based on open-loop modal resonance theory still belongs to stability-theory-based interpretation and is fundamentally different from the mechanism proposed in this paper.

### *B. Reproduction of oscillation phenomena of the Hami wind–thermal bundled power system*

The foregoing analysis demonstrates that, under specific operating conditions of the Hami wind–thermal bundled grid-connected power system, the poles associated with the DC voltage outer-loop mode of wind turbine generators and the shaft torsional oscillation mode of thermal generators may approach each other. In such a scenario, minor wind-power disturbances can excite torsional oscillations with large amplitudes. Figure S9 shows the high-pressure turbine speed deviation response of torsional oscillation mode 2 of thermal power plant B under random disturbances, obtained using the derived transfer function. Figure S9(A) presents the response to a single pulse disturbance with an amplitude of 0.01; Figure S9(B) shows the total response excited by zero-mean Gaussian white noise with a standard deviation of 0.0033. The disturbance is sampled at 1000 Hz and applied over 50 s, with nearly all samples falling within −0.01 to 0.01.

## ***Distinction between the proposed closely spaced pole-induced oscillations and forced Oscillations***

Forced oscillation theory provides an important framework for explaining sustained oscillations in power systems with grid-integrated renewable energy sources. Forced oscillations are excited by persistent periodic external disturbances; even for a stable system with all modes having positive damping, sustained oscillations at the excitation frequency can be maintained. Resonance occurs when the disturbance frequency approaches that of a lightly damped mode, substantially amplifying the oscillation amplitude. This feature distinguishes forced oscillations from oscillations caused by linear instability and nonlinear limit-cycle oscillations. The necessary conditions for forced oscillations are a sufficiently large periodic disturbance amplitude, a disturbance frequency close to the forced-mode frequency, and a lightly damped forced mode (*39-44*). The underlying mechanism is described mathematically by Eq. (15) (*40,45,46*):

$$A = \frac{F}{\sqrt{\left(\omega_n^2 - \omega_f^2\right)^2 + \left(2\zeta\omega_n\omega_f\right)^2}} \tag{15}$$

Here, $\omega_n$ and $\omega_f$ are the natural oscillation frequency of the forced mode and the disturbance frequency, respectively; $\zeta$ denotes the damping ratio of the forced mode, and $F$ represents the amplitude of the disturbance. Equation (15) shows that when the disturbance frequency equals the natural frequency of the forced mode, a smaller damping ratio yields a larger resonant peak. However, a smaller damping ratio also leads to a narrower resonant bandwidth, so a slight deviation of the disturbance frequency from the mode frequency reduces the oscillation amplitude substantially. Conversely, an increased damping ratio broadens the resonant bandwidth while markedly lowering the maximum resonant amplitude. There is therefore an inherent trade-off between the resonant bandwidth and the maximum resonant amplitude of forced oscillations. This inherent trade-off implies that a large resonant amplitude relies on a precise match between the disturbance frequency and the natural frequency of the lightly damped forced mode.

In the example system used to construct Fig. 1 in the Main Text, the poles $p_{5,6}$ associated with the 20 Hz oscillation mode have a real part of −0.03, corresponding to an extremely small damping ratio. Sinusoidal excitation signals with a peak value of 0.01 (ten times the amplitude of the random disturbance used in Fig. 1), zero initial phase, and frequencies of 20.0 Hz, 20.1 Hz, and 19.8 Hz are applied to this example system. The response of the 20.0 Hz mode is illustrated in Fig. S10(A). As observed in Fig. S10(A), the oscillation amplitude of the 20.0 Hz mode reaches 0.2 when the periodic disturbance frequency is 20.0 Hz. By contrast, the forced oscillation amplitude decreases markedly when the disturbance frequency deviates by merely 0.1 Hz or 0.2 Hz. When the real part of the poles associated with the 20.0 Hz mode is varied from −0.03 to −0.1, the responses of the 20.0 Hz mode under the aforementioned three periodic disturbance frequencies are shown in Fig. S10 (B). Fig. S10 (B) reveals that the oscillation amplitude decreases substantially even for the 20.0 Hz disturbance. Accordingly, forced oscillation theory emphasizes resonance between external excitation and an individual mode.

In contrast to the above characteristics, closely spaced pole-induced oscillations do not rely on specific external excitations. Their response behaviors are governed by the inherent system dynamics, representing the system’s intrinsic response to general random signals. Accordingly, closely spaced pole-induced oscillations are fundamentally distinct from forced oscillations in terms of mechanism, characteristics, and key influencing factors. We refer to this sustained large-amplitude oscillation under small perturbations, arising from closely spaced poles, as a stimulated oscillation.

# Supplementary Text

## Turbine-generator shaft torsional parameters

The turbine-generator shaft torsional parameters of Power Plant A provided by the manufacturer are listed in Table S3.

The natural torsional oscillation frequencies of the shaft system calculated from the above design parameters are:15.86Hz, 26.64Hz and 32.02Hz. The measured natural torsional oscillation frequencies of the shaft are: 15.34Hz, 25.24Hz, 30.70Hz. The shaft-system torsional parameters calibrated against the measured oscillation frequencies are listed in Table S4.

The nine-mass turbine-generator shaft torsional parameters of Power Plant B provided by the manufacturer are listed in Table S5. The natural torsional oscillation frequencies of the shaft system calculated from the above design parameters are:18.57Hz, 32.01Hz, 39.95Hz, 66.09Hz, 130.85Hz, 156.04Hz, 175.63Hz and 261.46Hz. The measured natural torsional oscillation frequencies of the shaft are: 18.25Hz, 31.45Hz, 35.45Hz. The four-mass shaft-system torsional parameters calibrated against the measured oscillation frequencies are listed in Table S6.

## Electrical parameters of turbine-generators

The electrical parameters of the generating units at Power Plants A and B are identical and are given in Table S7.

## AC system parameters

In the simplified equivalent system shown in Fig. S7, the AC system parameters are as follows: The resistance and reactance from bus C at the 220 kV wind farm collection substation to bus F at the 750 kV substation are 0.0697 p.u. and 0.742 p.u., respectively. The short-circuit reactance of transformer $T_{500}$ is 0.025 p.u. The resistance and reactance of the 500 kV transmission lines from the low-voltage side of transformer $T_{500}$ to Power Plant A and Power Plant B are 0.001 p.u. and 0.024 p.u., and 0.002 p.u. and 0.044 p.u., respectively. The combined resistance and reactance from 750 kV bus F to bus H, together with the equivalent AC source behind bus H, are 0.01 p.u. and 0.2 p.u., respectively. All p.u. quantities given above are referred to a base capacity of 1000 MVA.

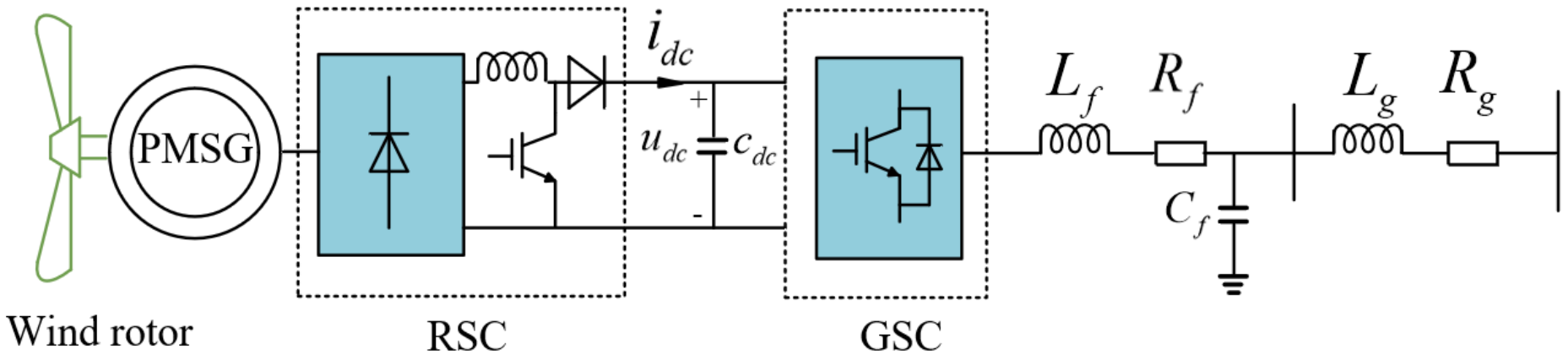

**Fig. S1. The topology of a PMSG-based wind turbine.**

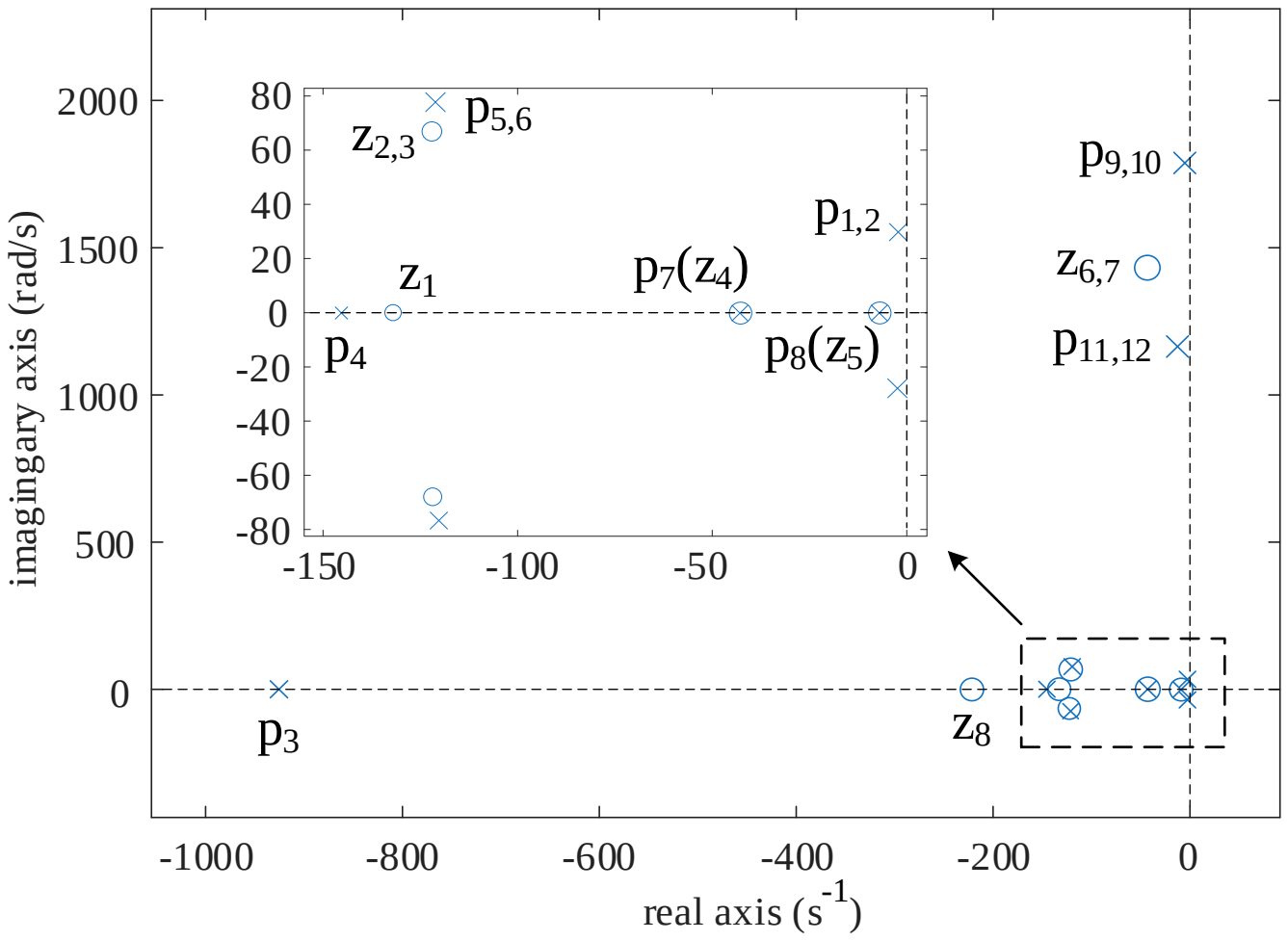

**Fig. S2. Pole-zero distribution of the transfer function for the grid-connected system of GSC.** Fig. S2 intuitively illustrates the distribution characteristics of the poles and zeros of the transfer function for the GSC grid-connected system. There are four pairs of complex conjugate poles, denoted as $p_{1,2}$, $p_{5,6}$, $p_{9,10}$, and $p_{11,12}$; four real poles, namely $p_3$, $p_4$, $p_7$, and $p_8$; two pairs of complex conjugate zeros, $z_{2,3}$ and $z_{6,7}$; and four real zeros, $z_1$, $z_4$, $z_5$, and $z_8$. Among them, the complex conjugate zeros $z_{2,3}$ lie close to the complex conjugate poles $p_{5,6}$, and the real zeros $z_1$, $z_4$ and $z_5$ lie near the real poles $p_4$, $p_7$ and $p_8$, respectively.

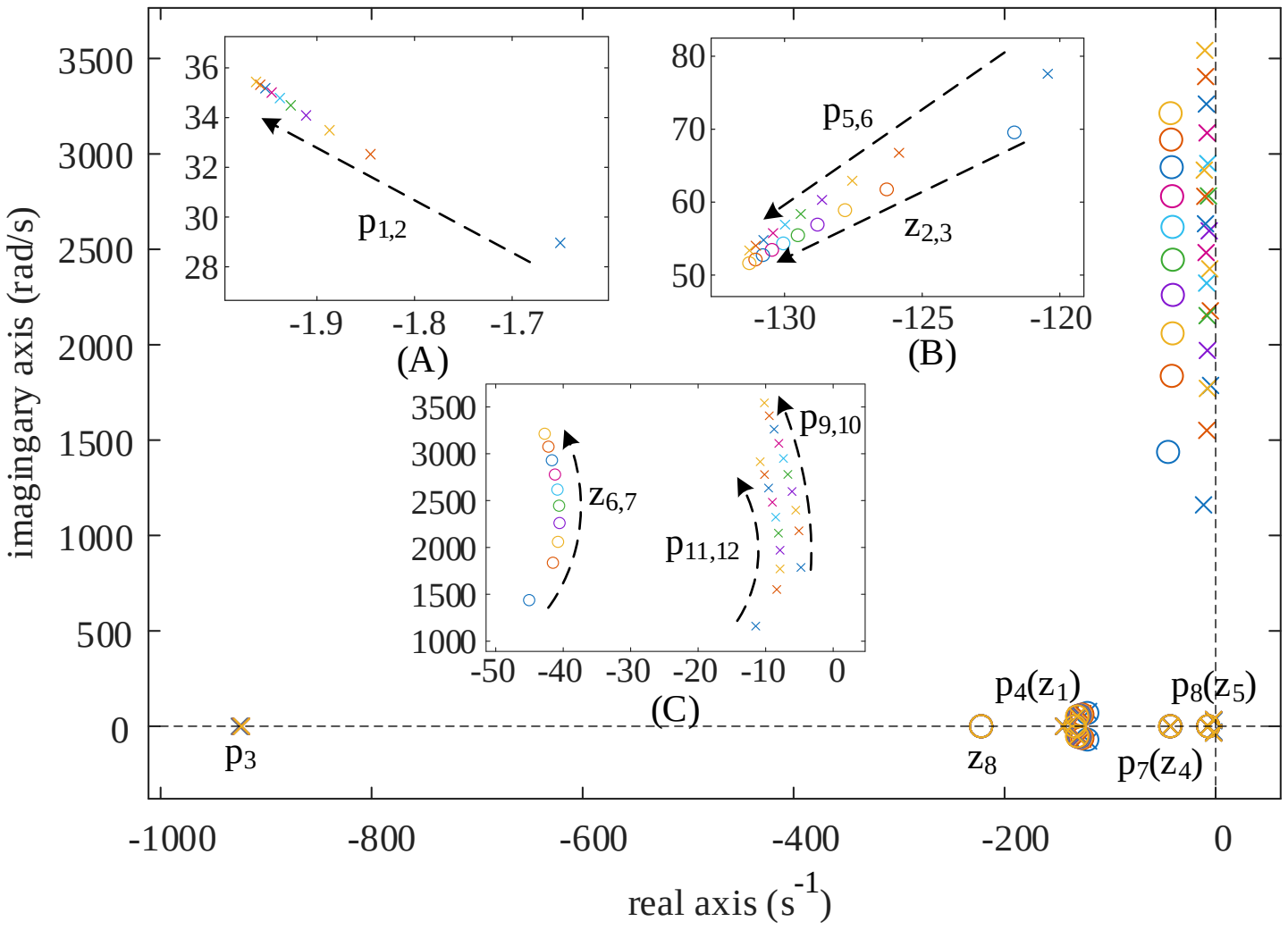

**Fig. S3 Pole-zero loci of the transfer function for the GSC grid-connected system as the AC system strength varies.** As can be observed from the three subplots, with increasing AC system strength, Fig. S3(A) shows that the poles $p_{1,2}$ of the DC voltage outer-loop mode shift toward the upper left of the complex plane; Fig. S3(B) indicates that the poles $p_{5,6}$

and zeros $z_{2,3}$ associated with the reactive current inner-loop mode move toward the lower left of the complex plane and become closer to each other; Fig. S3(C) reveals that as $L_g$ decreases, the frequencies of the poles $p_{9,10}$, $p_{11,12}$ for the high-frequency oscillation modes and the parallel-resonance blocking zeros $z_{6,7}$ increase accordingly. The underlying mechanism for the convergence of $p_{5,6}$ and $z_{2,3}$ is that, when the grid inductance $L_g$ decreases, the coupling between the d- and q-axis components weakens, and the dynamic behavior of the reactive current inner loop becomes less prominent in the d-axis active-power loop path.

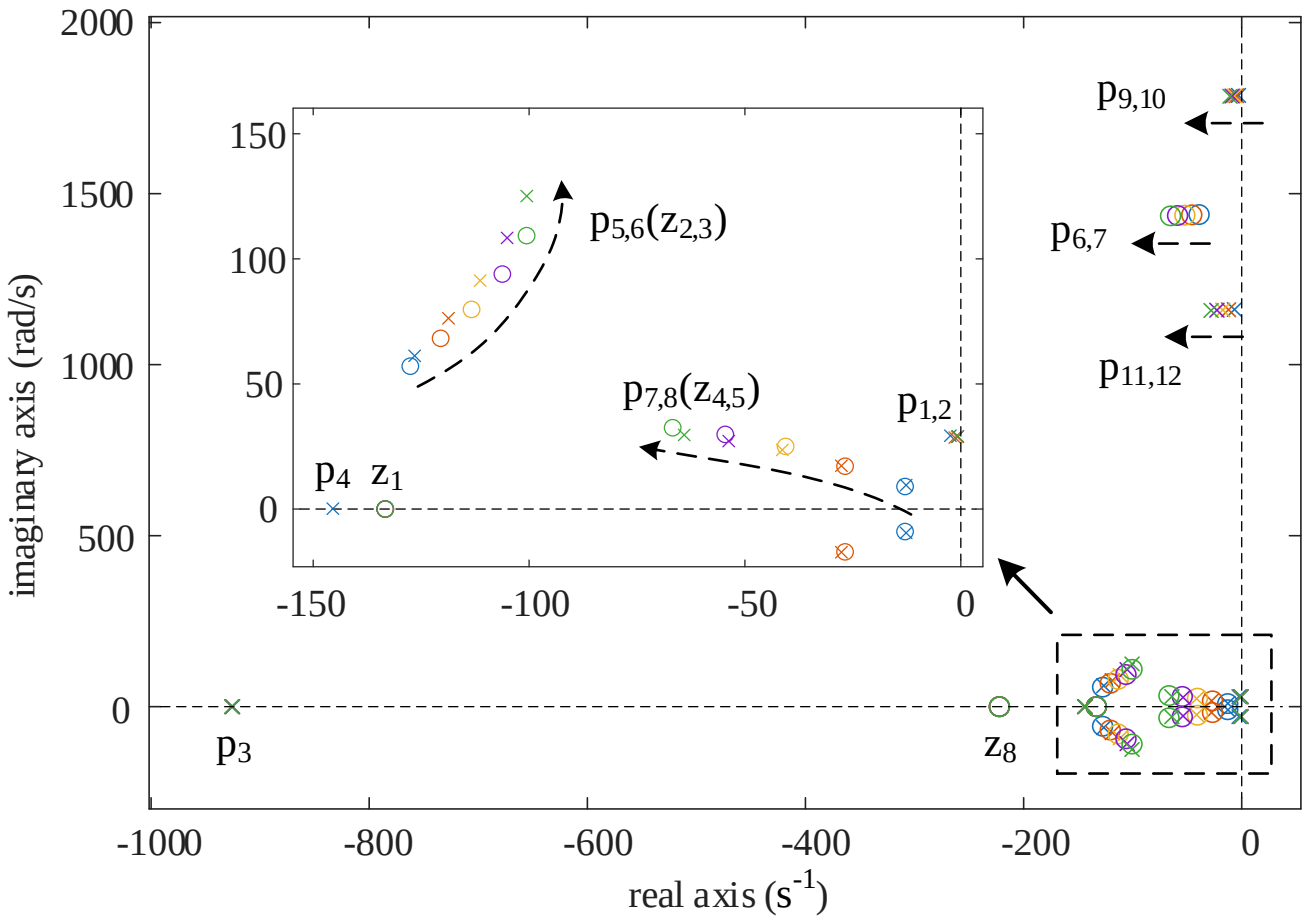

**Fig. S4. Pole-zero loci of the transfer function for the GSC grid-connected system as the PLL bandwidth varies.**

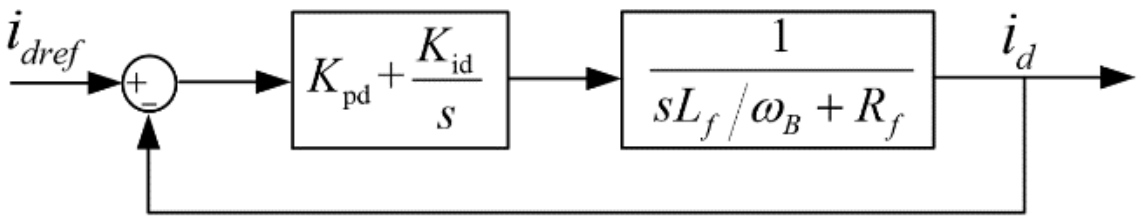

**Fig. S5. Block diagram of active current inner-loop control.**

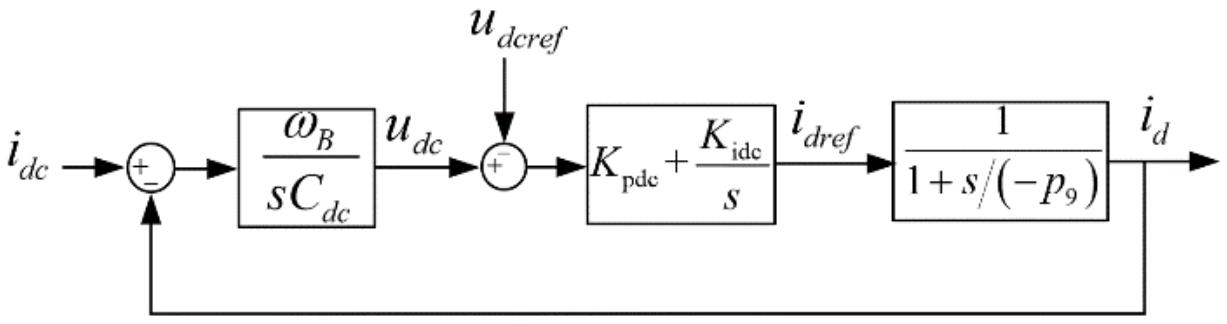

**Fig. S6. Block diagram of DC voltage outer-loop control**

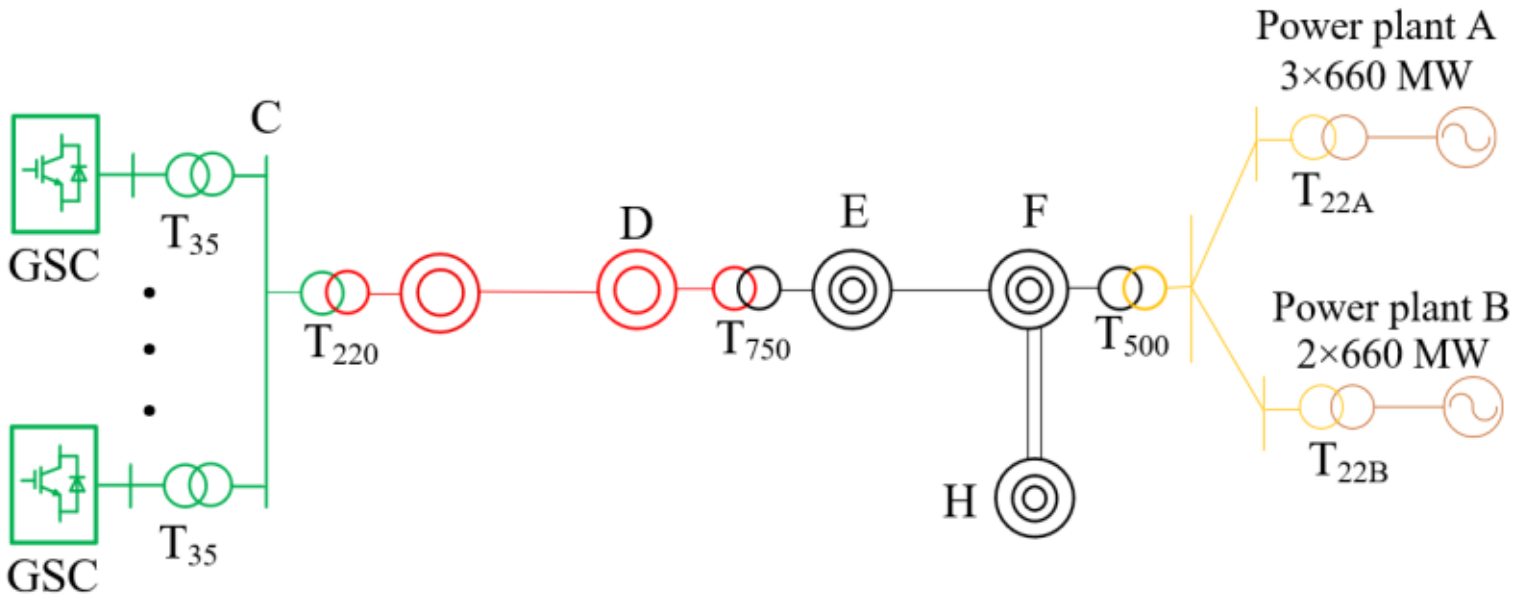

**Fig. S7. Simplified and equivalenced model of the Hami wind–thermal bundled power system.** In the fig. S7, $T_{35}$ is the 0.69/35 kV step-up transformer of each wind turbine, $T_{220}$ the 35/220 kV step-up transformer at the wind farm collection station, $T_{750}$ the 220/750 kV step-up transformer, $T_{500}$ the 500/750 kV step-up transformer, and $T_{20A}$ and $T_{20B}$ the 22/500 kV step-up transformers for each unit of Power Plant A and Power Plant B, respectively.

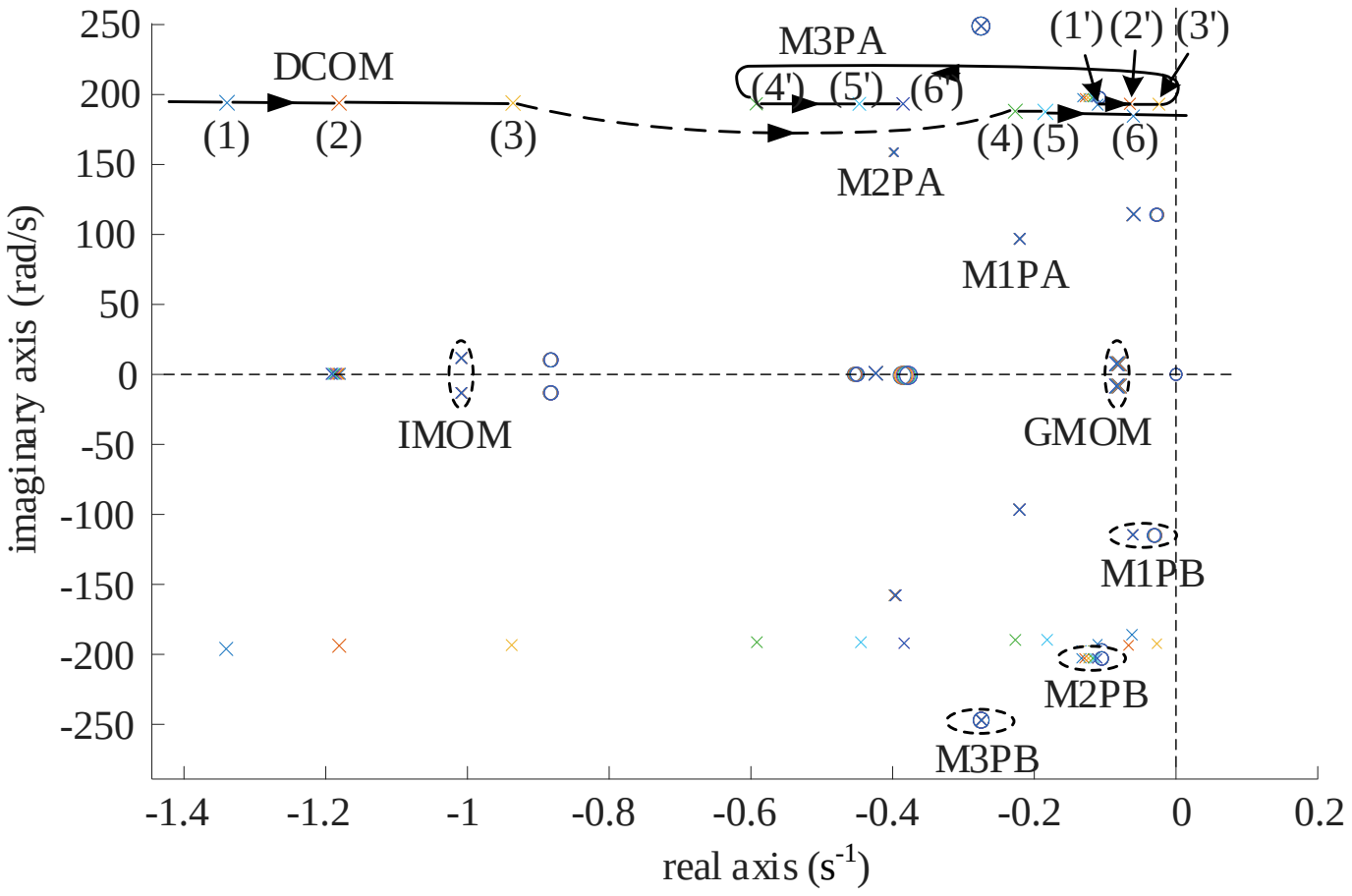

**Fig. S8 Pole–Zero Distribution and Loci of the Transfer Function Model for the Hami Wind–Thermal Bundled Power System**

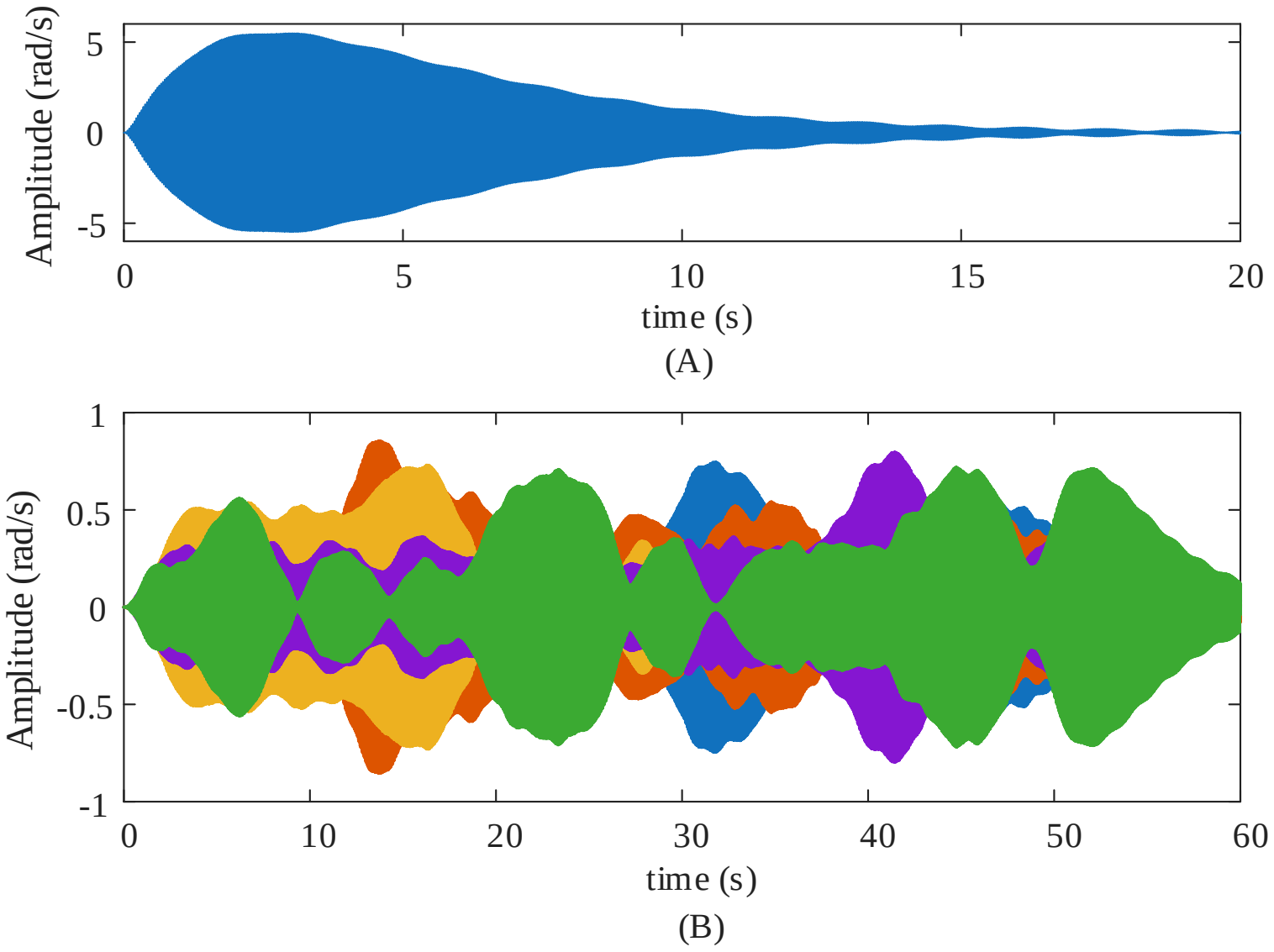

**Fig. S9 Reproduction of speed deviation of torsional oscillation mode 2 of Plant B under pulse and random disturbances**

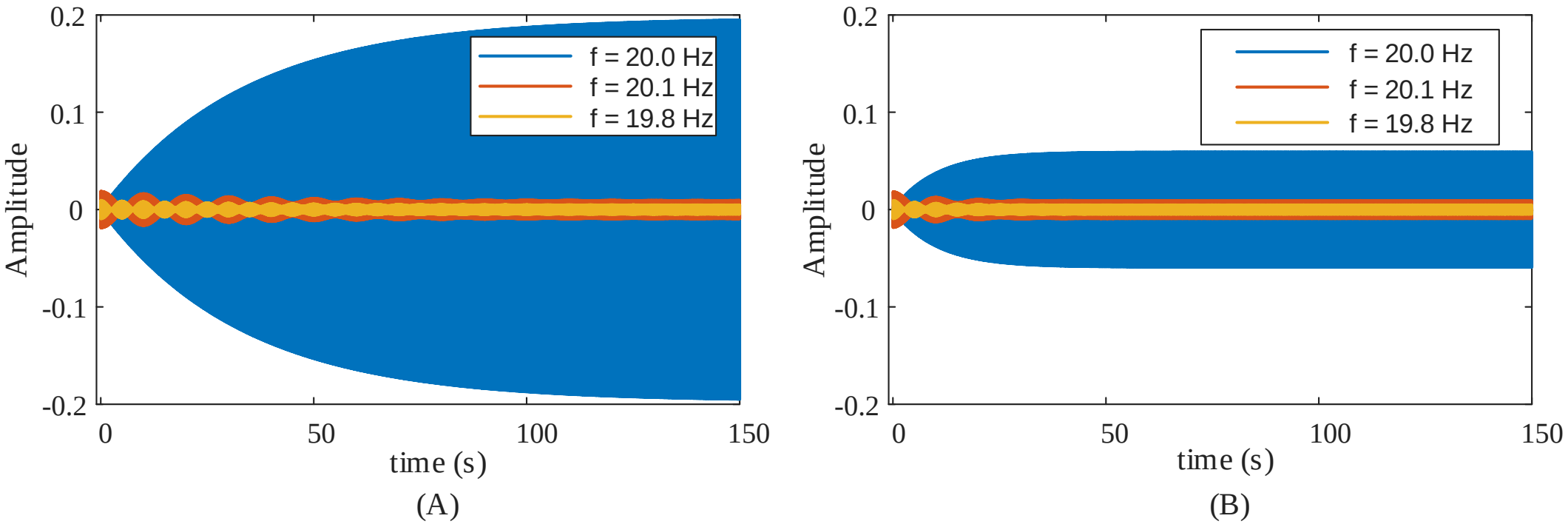

**Fig. S10. Responses of the 20.0 Hz mode to periodic disturbances at 20.0 Hz, 20.1 Hz, and 19.8 Hz**

| | | | | | |
|---|---|---|---|---|---|
| $S_B$/MVA | $U_B$ /kV | $U_{dcB}$ /kV | | | |
| 1.58 | 0.69 | 1.20 | | | |
| $L_f$/H | $R_f/\Omega$ | $C_f$/uF | $C_{dc}$/uF | $R_g$/p.u. | $L_g$/p.u. |
| 0.000 15 | 0.01 | 600.00 | 60 000.00 | 0.01 | 0.80 |
| $K_{pdc}$ | $K_{idc}$ | $K_{pd}$ | $K_{id}$ | $K_{pq}$ | $K_{iq}$ |
| 0.3 | 66.67 | 0.5 | 66.67 | 0.10 | 10.00 |
| $K_{pPPL}$ | $K_{iPLL}$ | | | | |
| 50.00 | 300.00 | | | | |

**Table S1. Parameters of the GSC grid-connected system.** Herein, the grid inductor $L_g$ is set to 0.8 p.u., which corresponds to a typical weak AC grid with a short-circuit ratio (SCR) of 1.25.

| Modes | Poles | Zeros |
|---|---|---|
| DC voltage outer-loop mode | $p_{1,2} = -1.65 \pm 28.96i$ | |
| active current inner-loop mode | $p_3 = -925.44$ | |
| | $P_4 = -143.79$ | $z_1 = -133.33$ |
| reactive current inner-loop mode | $p_{5,6} = -120.44 \pm 77.60i$ | $z_{2,3} = -121.65 \pm 69.56i$ |
| PLL mode | $p_7 = -42.89$ | $z_4 = -42.79$ |
| | $p_8 = -7.07$ | $z_5 = -7.00$ |
| High-frequency modes | $p_{9,10} = -4.77 \pm 1786.40i$ | $z_{6,7} = -45.04 \pm 1437.91i$ |
| | $p_{11,12} = -11.47 \pm 1160.41i$ | |
| | | $z_8 = -222.22$ |

**Table S2. Pole-zero of the transfer function for the GSC grid-connected system.**

| | **Equivalent inertia, M** ($kg.m^2$) | **Equivalent stiffness, K** (N.m/rad) |
|---|---|---|
| HPT | **5032** | |
| | | $0.9809 \times 10^8$ |
| LPT-A | **14698** | |
| | | $1.444 \times 10^8$ |
| LPT-B | **14887** | |
| | | $1.9423 \times 10^8$ |
| GEN | **9860** | |

**Table S3. Turbine-generator shaft torsional parameters of Power Plant A provided by the manufacturer**

| | **Equivalent inertia, M** ($kg.m^2$) | **Equivalent stiffness, K** (N.m/rad) |
|---|---|---|
| HPT | **5032** | |
| | | $0.874547 \times 10^8$ |
| LPT-A | **14698** | |
| | | $1.377856 \times 10^8$ |
| LPT-B | **14887** | |
| | | $1.761 \times 10^8$ |
| GEN | **9860** | |

**Table S4. Shaft-system torsional parameters of Power Plant A calibrated against the measured oscillation frequencies**

| | **Equivalent inertia, M** ($kg.m^2$) | **Equivalent stiffness, K** (N.m/rad) |
| --- | --- | --- |
| HPT | 722.4 | |
| | | $0.9353×10^8$ |
| IPT-A | 1641.0 | |
| | | $9.671×10^8$ |
| IPT-B | 1790.0 | |
| | | $2.007×10^8$ |
| LPT-A | 12410.0 | |
| | | $2.004×10^8$ |
| LPT-B | 12500.0 | |
| | | $1.813×10^8$ |
| GEN-A | 4314.0 | |
| | | $33.100×10^8$ |
| GEN-B | 3336.0 | |
| | | $27.700×10^8$ |
| GEN-C | 2875.0 | |
| | | $0.9484×10^8$ |
| EXC | 131.0 | |

**Table S5. Turbine-generator shaft torsional parameters of Power Plant B provided by the manufacturer.** In the table, HPT, IPT-A, IPT-B, LPT-A, LPT-B, GEN-A, GEN-B, GEN-C, and EXC denote the mass blocks of the high-pressure turbine, intermediate-pressure turbines A and B, low-pressure turbines A and B, generators A, B and C, and the exciter, respectively.

| | **Equivalent inertia, M** ($kg.m^2$) | **Equivalent stiffness, K** (N.m/rad) |
| --- | --- | --- |
| HPT | 4153 | |
| | | $1.5846×10^8$ |
| LPT-A | 12410 | |
| | | $2.0916×10^8$ |
| LPT-B | 12500 | |
| | | $1.7532×10^8$ |
| GEN | 11656 | |

**Table S6. Shaft-system torsional parameters of Power Plant B calibrated against the measured oscillation frequencies.** In Table 6, HPT represents the aggregated moments of inertia of the three mass blocks HPT, IPT-A and IPT-B from Table 5, while GEN represents the aggregated moments of inertia of the four mass blocks GEN-A, GEN-B, GEN-C and EXC from Table 5.

| Rated capacity （MVA) | Xd (p.u.) | Xd´ (p.u.) | Td0´ (s) | Xd´´ (p.u.) | Td0´´ (s) |
| --- | --- | --- | --- | --- | --- |
| 733 | 2.08 | 0.305 | 8.45 | 0.212 | 0.047 |
| Rated voltage (kV) | Xq (p.u.) | Xq´ (p.u.) | Tq0´ (s) | Xq´´ (p.u.) | Tq0´´ (s) |
| 22.0 | 2.08 | 0.425 | 0.939 | 0.212 | 0.066 |

**Table S7. Electrical parameters of generating units at Power Plants A and B.** In addition, T20A and T20B each have a rated capacity of 780 MVA and a short-circuit reactance of 16%.